\documentclass[aps,prl,reprint,superscriptaddress]{revtex4-2}
\usepackage{amsmath,amssymb,mathrsfs,hyperref,tikz}
\usetikzlibrary{arrows.meta,positioning}
\hypersetup{hidelinks}
\newcommand{\dif}{\mathrm{d}}
\begin{document}
\raggedbottom

\title{Accelerating Kerr--Newman--NUT Black Holes in the Bertotti--Robinson Universe}
\author{Kenneth Hong}
\affiliation{Department of Physics, National University of Singapore, Singapore}
\date{21 December 2026}
\begin{abstract}
We present a new form of the nonaligned type-D Einstein--Maxwell solutions of Ovcharenko and Podolsk\'y, describing accelerating Kerr--Newman--NUT black holes in a Bertotti--Robinson electromagnetic background. In the absence of the background field, the metric reduces to the aligned Pleba\'nski--Demia\'nski solution in the $A^+$ form. We examine the horizon and rod structures and show that the axial conformal ends are locally described by the Bertotti--Robinson geometry. In the NUT-free sector, electromagnetic equilibrium requires $Am=Be$, with balanced rotating black holes lying in the subcritical acceleration regime. Neutral extremal horizons exhibit electromagnetic flux expulsion, while balanced charged extremal black holes have the near-horizon geometry and electromagnetic field of extremal Kerr--Newman black holes with effective parameters.
\end{abstract}
\maketitle
\textit{Introduction.---} The Pleba\'nski--Demia\'nski family \cite{PD} describes aligned type-D electrovacua. The homogeneous Bertotti--Robinson universe \cite{Bertotti,Robinson} provides an electromagnetic background for static black holes \cite{AG,AstRN}, including dilatonic extensions \cite{HongD}. The subcritical accelerating neutral sector was identified in Ref.~\cite{HongS}, and electromagnetic acceleration of charged black holes in this background was studied in Ref.~\cite{AlekCharged}. The nonaligned solutions of Ovcharenko and Podolsk\'y \cite{OP,PO,KN} include rotating black holes in a Bertotti--Robinson electromagnetic background. The uniqueness result of Ref.~\cite{OPunique} characterizes the canonical family under its stated hypotheses, while the parametrization of Ref.~\cite{FT} exhibits additional electromagnetic freedom.

We adapt the projective structure of the aligned $A^+$ form \cite{OPA} to obtain a six-parameter representation of a sector of this family. Acceleration and NUT charge remain independently accessible when the Kerr parameter vanishes. The factorized radial function separates the black-hole roots from those associated with acceleration and the background field. We examine the horizon and rod structures, conformal ends, axial equilibrium and extremal limits. Independent constructions and detailed analyses of the nonrotating sectors are given in companion manuscripts \cite{RNBRNUT,ARNBR}.

\textit{The solution.---} Let $x=\cos\theta$, with the north axis at $x=1$. The parameters $(m,a,n,e,B,A)$ are the mass, Kerr, NUT, intrinsic charge, background-field and acceleration coefficients, respectively. Their interpretation as normalized conserved quantities requires a choice of Killing basis and axial identification. The line element is
\begin{equation}
 \dif s^2=\frac1{U}\left[-\frac Q{\rho^2}\vartheta^2+\frac P{\rho^2}\psi^2+\rho^2\left(\frac{\dif r^2}{Q}+\frac{\dif x^2}{P}\right)\right],
\end{equation}
where $\vartheta=\mathcal A\,\dif t+\mathcal B\,\dif \varphi$, $\psi=\mathcal C\,\dif t-\mathcal D\,\dif \varphi$, and
\begin{align}
\mathcal A&=1+A^2(n^2-a^2)x^2,\\
\mathcal B&=a+2nx+ax^2-2a\mathcal A,\\
\mathcal C&=a+2Anr+A^2ar^2,\\
\mathcal D&=r^2+n^2-a^2+2a\mathcal C.
\end{align}
The complex denominator and its norm are
\begin{align}
\zeta &=r+A(n^2-a^2)x\notag\\
 &\quad+i[n+ax+Ar(a+nx)],\\
\rho^2&=\zeta \bar \zeta=\mathcal A\mathcal D+\mathcal B\mathcal C.
\end{align}
The remaining functions are
\begin{align}
\Delta&=r^2-2mr+a^2-n^2+e^2,\\
\nu&=Be\sqrt{\frac{1+A^2(a^2-n^2)}{1+A^2a^2}},\\
U=\Omega^2&=(1+\nu x-Arx)^2+B^2\Delta(1-x^2),\\
Q&=\Delta[1-(\nu-Ar)^2+B^2\Delta],\\
P&=(1-x^2)\{(1+\nu x)^2-2Amx(1+\nu x)\notag\\
&\quad+A^2(a^2-n^2+e^2)x^2\notag\\
&\quad-B^2(m^2+n^2-a^2-e^2)(1-x^2)\}.
\end{align}
The electromagnetic gauge potential is
\begin{align}
A_{\rm EM}=\frac{1}{B\rho^2}\big\{&[(a+Anr)\Omega\notag\\
&-(n+ax+Ar(a+nx))\Omega_{,x}]\vartheta\notag\\
&+[(r+A(n^2-a^2)x)\Omega_{,r}-\Omega]\psi\big\}.
\end{align}
The Maxwell field is $F=\dif A_{\rm EM}$. We use the orientation $\dif t\wedge \dif r\wedge \dif x\wedge \dif \varphi$. For electromagnetic flux calculations we use the complex potential defined in the End Matter. The background-free limit is taken after replacing $\Omega$ by $\Omega-(1-Arx)$ in the potential, which subtracts a locally closed one-form. We work on real nondegenerate patches with $U>0$, $\rho^2>0$ and, in the exterior, $P,Q>0$. The square root defining $\nu$ is taken on its real branch.

The physical chart is obtained from the canonical OP solution by a separated fractional-linear transformation. The map and its normalization are summarized in the End Matter. In the separated orthonormal frame defined there, the complex Maxwell tensor $\mathscr F=F-i\star F$ has components
\begin{equation}
\mathscr F_{13}=\frac{B\sqrt{PQ}}{\Omega\zeta},\qquad \mathscr F_{20}=i\mathscr F_{13}.\label{eq:nonalignment}
\end{equation}
For $B\ne0$ these components are nonzero in the regular exterior. The Maxwell principal null directions do not coincide with both repeated Weyl principal null directions. Double alignment is recovered in the regular background-free limit. 

\begin{figure*}[t]
\centering
\begin{tikzpicture}[>=Stealth, every node/.style={font=\scriptsize}, b/.style={draw,align=center,minimum height=6mm}, x=1cm,y=1cm]
\node[b] (top) at (0,0) {Accelerating KN--NUT--BR};
\node[b] (st) at (-5,-1.2) {KN--NUT--BR};
\node[b] (pd) at (0,-1.2) {Aligned accelerating KN--NUT};
\node[b] (nut) at (5,-1.2) {Accelerating RN--NUT--BR};
\node[b] (kn) at (-5,-2.4) {KN--BR};
\node[b] (tn) at (0,-2.4) {Accelerating charged Taub--NUT};
\node[b] (rn) at (5,-2.4) {Accelerating RN--BR};
\node[b] (k) at (-5,-3.6) {Kerr--BR};
\node[b] (cm) at (0,-3.6) {Charged C-metric};
\node[b] (vtn) at (0,-4.8) {Vacuum type-D accelerating\\Taub--NUT};
\node[b] (s) at (5,-3.6) {Accelerating Schwarzschild--BR};
\node[b] (ak) at (-5,-4.8) {Accelerating Kerr--BR};
\node[b] (sr) at (5,-4.8) {RN--BR};
\node[b] (br) at (5,-6) {BR universe};
\draw[->] (top)--node[above left]{$A=0$}(st);
\draw[->] (top)--node[right]{$B=0$}(pd);
\draw[->] (top)--node[above right]{$a=0$}(nut);
\draw[->] (st)--node[right]{$n=0$}(kn);
\draw[->] (pd)--node[right]{$a=0$}(tn);
\draw[->] (nut)--node[right]{$n=0$}(rn);
\draw[->] (kn)--node[right]{$e=0$}(k);
\draw[->] (tn)--node[right]{$n=0$}(cm);
\draw[->] (tn.west) -- (-2.9,-2.4) -- (-2.9,-4.8) -- node[midway,above=3pt]{$e=0$} (vtn.west);
\draw[->] (rn)--node[right]{$e=0$}(s);
\draw[->] (top.west) -- (-8.2,0) -- (-8.2,-4.8) -- node[midway,above=3pt]{$n=e=0$} (ak.west);
\draw[->] (ak)--node[right]{$A=0$}(k);
\draw[->] (rn.east) -- (7.2,-2.4) -- (7.2,-4.8) -- node[midway,above=3pt]{$A=0$} (sr.east);
\draw[->] (s.west) -- (2.5,-3.6) -- (2.5,-6) -- node[midway,above=3pt]{$m=0$} (br.west);
\end{tikzpicture}
\caption{Selected metric specializations. The background-free potential is obtained after the gauge subtraction described in the text.}\label{fig:limits}
\end{figure*}
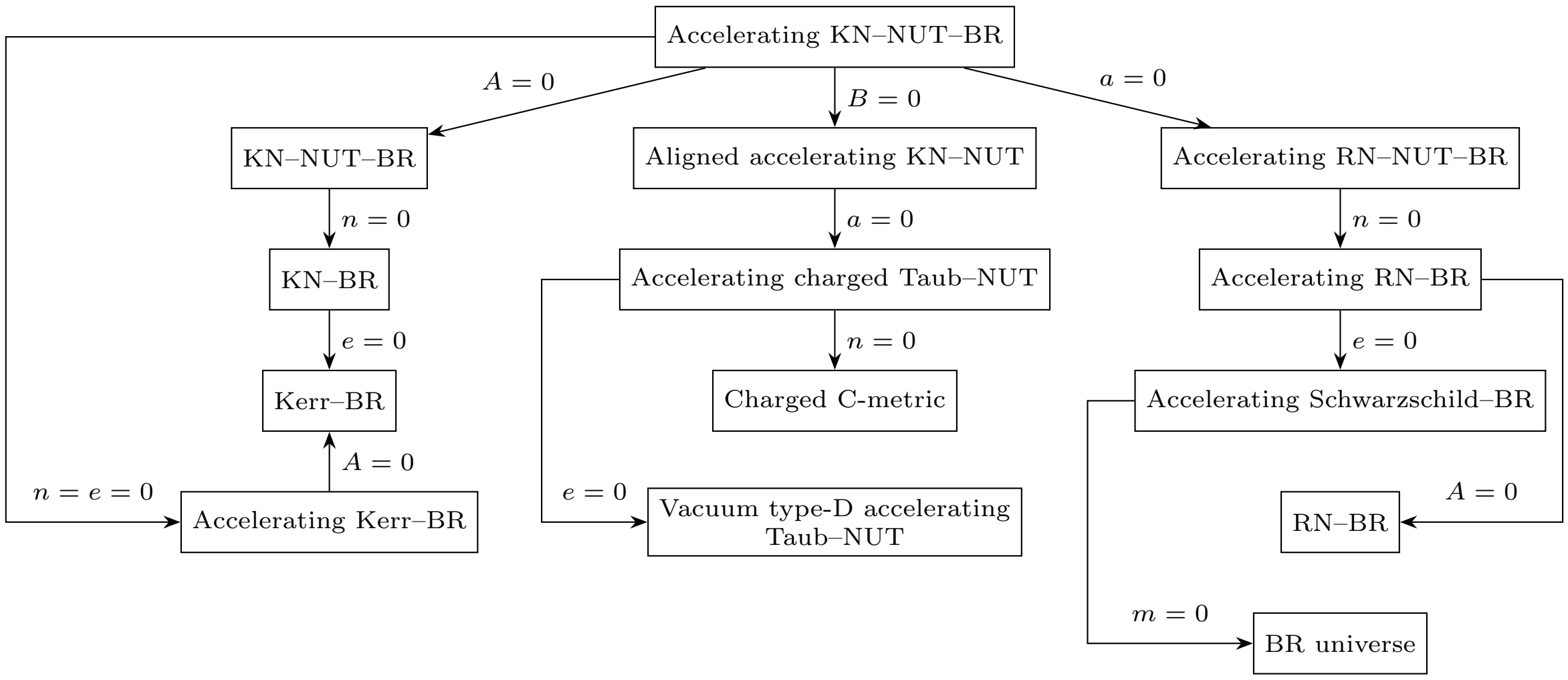

\textit{Limiting cases.---} The aligned Pleba\'nski--Demia\'nski metric in the $A^+$ form \cite{OPA} follows at $B=0$; at $A=0$ the stationary Carter form is recovered. The simultaneous specialization $a=n=0$ is static, and its real magnetic potential reduces to $(\Omega-r\Omega_{,r})\,\dif \varphi/B$. This gives the accelerating RN--BR representation \cite{ARNBR}; setting $A=0$ subsequently gives its centered stationary counterpart \cite{RNBRNUT}. The nonaccelerating sector with $a=0$ retains the NUT parameter and is also studied in Ref.~\cite{RNBRNUT}. Figure~\ref{fig:limits} summarizes selected metric limits.
The background-free Maxwell limit can also be displayed explicitly. On the branch $1-Arx>0$, the subtracted conformal function divided by $B$ tends to $ex\sqrt{[1+A^2(a^2-n^2)]/(1+A^2a^2)}$. Its substitution gives the real potential
\begin{align}
A_{{\rm EM},B=0}=-\frac{e}{\rho^2}&\sqrt{\frac{1+A^2(a^2-n^2)}{1+A^2a^2}}\notag\\
&\times[(n+Aar)\vartheta+x\psi].
\end{align}
In particular, for $A=n=0$ this is the magnetic Kerr--Newman potential. Direct differentiation of this potential gives $F_{13}=F_{20}=0$ in the separated orthonormal frame, confirming double alignment. The explicit parameter dictionary with the published charged accelerating representation is not established here. The metric limit itself is immediate: $Q=(1-A^2r^2)\Delta$ and $P=(1-x^2)[1-2Amx+A^2(a^2-n^2+e^2)x^2]$. The order of the metric specializations is immaterial on regular patches; the gauge subtraction is needed only to exhibit a finite potential at $B=0$.

At $a=0$, the denominator is $\rho^2=(r+An^2x)^2+n^2(1+Arx)^2$, and the Killing forms become 
\begin{align}
\vartheta&=(1+A^2n^2x^2)\,\dif t+2nx\,\dif \varphi,\\
\psi&=2Anr\,\dif t-(r^2+n^2)\,\dif \varphi.
\end{align}
Setting $B=e=0$ in this zero-Kerr sector gives the vacuum type-D accelerating Taub--NUT metric, with vanishing Maxwell field. The radial Killing direction varies with $r$ when $An\ne0$, even at zero Kerr rotation. 

Setting $m=a=n=e=0$ gives
\begin{align}
 \dif s^2={1\over\Omega^2}\bigg[&-[1+(B^2-A^2)r^2]\,\dif t^2\notag\\
 &+{\dif r^2\over1+(B^2-A^2)r^2}\notag\\ &+r^2\left({\dif x^2\over1-x^2}+(1-x^2)\,\dif \varphi^2\right)\bigg],
\end{align}
where $\Omega^2=(1-Arx)^2+B^2r^2(1-x^2)$. The metric inside the conformal factor has constant curvature $A^2-B^2$, so the Weyl tensor vanishes. For $B\ne0$, put $X=(1-Arx)/\Omega$. The magnetic potential is $X\,\dif \varphi/B$, and direct differentiation gives $g^{\mu\nu}X_{,\mu}X_{,\nu}=B^2(1-X^2)$ and $g_{\varphi\varphi}=(1-X^2)/B^2$. Thus $F_{\mu\nu}F^{\mu\nu}=2B^2$ and $F_{\mu\nu}(\star F)^{\mu\nu}=0$. Together with the electrovacuum equations, these identify the local background as Bertotti--Robinson with radius $1/|B|$. The supercritical frame has a radial Killing horizon at $r=(A^2-B^2)^{-1/2}$, whereas the subcritical and critical frames have no finite positive radial horizon. These are different Killing charts of the same local background, not distinct electromagnetic universes. This specialization is distinct from the conformal-end limit of a massive solution.

\textit{Horizons and acceleration regimes.---} For $\sigma^2=m^2+n^2-a^2-e^2>0$, the black-hole radial roots are $r_\pm=m\pm\sigma$. The other radial roots are those of the second factor of $Q$, whose leading coefficient is $B^2-A^2$. More explicitly, the additional roots solve
\begin{align}
0={}&(B^2-A^2)(r-m)^2+2A(\nu-Am)(r-m)\notag\\
&+1-(\nu-Am)^2-B^2\sigma^2.
\end{align}
The critical case $A^2=B^2$ reduces this equation to a linear one unless its linear coefficient also vanishes. The number of exterior horizons also depends on the ordering of the roots. For a simple horizon in the displayed Killing basis, $\omega_H=\mathcal C_H/\mathcal D_H$, $\kappa_H=|Q'_H|/(2|\mathcal D_H|)$. For a constant-$t$ section with period $2\pi C$, the area is $4\pi C|\mathcal D_H|/[1-(\nu-Ar_H)^2]$ at a root of $\Delta$ with $|\nu-Ar_H|<1$. These quantities depend on the section and Killing normalization; in particular NUT identifications require care.

The sign of $B^2-A^2$ distinguishes the subcritical, critical and supercritical radial polynomials. In the supercritical case positivity just outside the outer black-hole root implies a further root at larger $r$, whereas in the critical case the existence of such a root depends on the linear coefficient. 

The additional radial roots are governed by the discriminant $\mathfrak D=B^2(\nu-Am)^2-(B^2-A^2)(1-B^2\sigma^2)$.

\textit{Bertotti--Robinson end.---} For $A,B>0$, the north axial zero of $U$ occurs at $r_0=(1+\nu)/A$. Write $\Delta_0=\Delta(r_0)>0$, $\rho_0^2=\rho^2(r_0,1)>0$. With $r=r_0+\epsilon R$, $x=1-\epsilon^2Y^2/2$, one finds $U=\epsilon^2(A^2R^2+B^2\Delta_0Y^2)+O(\epsilon^3)$, $Q\to B^2\Delta_0^2$, and $P/\epsilon^2\to A^2\Delta_0Y^2$. Adapting time to the north axis and scaling it by $\epsilon$, then setting $AR=s\cos\chi$, $B\sqrt{\Delta_0}Y=s\sin\chi$, yields
\begin{equation}
 \dif s^2_{\rm lim}=L^2\left[\frac{-\dif T^2+\dif s^2}{s^2}+\dif \chi^2+\sin^2\chi\,\dif \Phi^2\right],
\end{equation}
where $L^2=\rho_0^2/(A^2B^2\Delta_0^2)$, generally different from $1/B^2$. The limiting complex potential is $\bar \zeta_0(i\,\dif T/s-\cos\chi\,\dif \Phi)/(AB\Delta_0)$, with coefficient of magnitude $L$. The limiting Ricci scalar vanishes, while $R_{\mu\nu}R^{\mu\nu}=4/L^4$ and $R_{\mu\nu\lambda\sigma}R^{\mu\nu\lambda\sigma}=8/L^4$. The Weyl tensor of the limiting geometry vanishes. The phase of $\bar \zeta_0$ fixes the electric and magnetic components of the homogeneous limiting field. The azimuthal period of the limiting sphere is inherited from the original axis: if its cone-angle coefficient is $c_{\rm N}$, the period is $2\pi c_{\rm N}$. Thus local axial regularity is precisely the condition for a regular limiting sphere, provided the full angular interval is present. An exterior patch reaches this end if, for example, $\nu-1<Ar_+<1+\nu$, $|\nu-Am|+\sqrt{m^2+n^2-a^2-e^2}\max(A,B)<1$, and $r_+>A|n^2-a^2|$.

At the conformal end, $Q(r_0)=B^2\Delta_0^2\ne0$; the scaling limit is not a near-horizon limit. If the entire limiting angular sphere is present, its area is $4\pi c_{\rm N}L^2$ and its complex Maxwell flux divided by $4\pi$ is $c_{\rm N}\bar \zeta_0/(AB\Delta_0)$. The flux is that of the conformal end, not the black-hole monopole. The inequalities given above ensure positivity of the radial and angular functions along an open exterior patch: the second radial factor is positive between $r_+$ and $r_0$, and the angular bracket can be written as $[1+(\nu-Am)x]^2-(m^2+n^2-a^2-e^2)[A^2x^2+B^2(1-x^2)]$. They are sufficient rather than necessary conditions and do not assert global causal regularity.

Set $\tau=t+\mathcal B(1)\varphi/\mathcal A(1)$ and $\tau=\epsilon T_0$. Assuming $\mathcal A(1)\ne0$, the coordinates in the limiting metric are
\begin{align}
T&=\frac{AB^2\Delta_0^2\mathcal A(1)}{\rho_0^2}T_0,\\
\Phi&=\frac{A^2\Delta_0}{\mathcal A(1)}\varphi.
\end{align}
 In the original coordinates the conformal end lies at a finite radial coordinate. Its infinite proper distance along a fixed limiting angular direction follows from the radial line element $L\,\dif s/s$.  The south axis has a second candidate zero at $r=(\nu-1)/A$; whether it belongs to the same extended spacetime is not implied by the local north-end calculation.

\textit{Weyl rod structure.---} In the displayed Killing normalization the determinant of the Killing block is $-PQ/U^2$. The canonical Weyl radius (distinct from the metric denominator $\rho$) is therefore $\varrho=\sqrt{PQ}/U$. Choosing the orientation of its harmonic conjugate $z$ by increasing $z$ along the north axis gives
\begin{align}
z_{,r}&=-P'/ (2U)+PU_{,x}/U^2,\\
z_{,x}&=Q'/ (2U)-QU_{,r}/U^2.
\end{align}
At the outer root of $\Delta$, integration of the second equation between the poles gives the finite horizon rod length $2\sigma$, provided $|\nu-Ar_+|<1$. The rod length refers to the specified Killing normalization. The axial directions are proportional to $(-\mathcal B,\mathcal A)$ evaluated at the respective poles, and the radial horizon directions to $(\mathcal D,\mathcal C)$ evaluated at their roots. Even at $a=0$, the latter directions are generally distinct when $An\ne0$.

\begin{figure}[t]
\centering
\begin{tikzpicture}[x=0.85cm,y=0.65cm,font=\scriptsize]
\draw[<-] (0,0)--(1,0);\draw[line width=2pt] (1,0)--(2.4,0);\draw (2.4,0)--(4,0);\draw[line width=2pt] (4,0)--(5.4,0);\draw[->] (5.4,0)--(6.4,0);
\foreach \x/\lab in {1/1,2.4/2,4/3,5.4/4}{\fill (\x,0) circle (1.3pt);\node[below] at (\x,0) {$z_{\lab}$};}
\node[above] at (.5,0) {N};\node[above] at (1.7,0) {$r_{\rm A}$};\node[above] at (3.2,0) {S};\node[above] at (4.7,0) {$r_+$};\node[above] at (5.9,0) {N};
\node at (1.7,-.85) {$L_{\rm A}$};\node at (3.2,-.85) {$L_{\rm S}$};\node at (4.7,-.85) {$2\sigma$};
\end{tikzpicture}
\caption{Boundary rod ordering of the admissible two-horizon block, not to scale. Thick segments are radial horizons; N and S denote the north and south axial directions. Both infinite endpoints approach the north BR end.}\label{fig:five}
\end{figure}
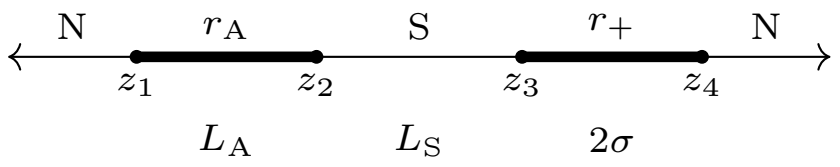

For an admissible two-horizon block the additional horizon has rod length $2\sqrt{\mathfrak D}/B^2$. The north BR end splits the north axis into two infinite segments (Fig.~\ref{fig:five}); the turning points are given in the End Matter.

\textit{Axial regularity and equilibrium.---} In the presence of NUT charge, the axial Killing directions need not coincide, and a single choice of time coordinate need not remove both string singularities. Electromagnetic removal of axial defects has also been studied for rotating charged black holes in external fields \cite{BK}. We restrict the equilibrium calculation to $n=0$, for which both axes have a common Killing generator.

For $n=0$ the common axial generator is $v=\partial_\varphi-2A^2a^3\partial_t/(1-A^2a^2)$. With period $2\pi C$ along $v$, the difference of the two cone-angle coefficients is
\begin{equation}
 c_{\rm N}-c_{\rm S}=\frac{4C(Be-Am)}{|1-A^2a^2|}.
\end{equation}
Both axes can be regularized on an admissible branch when $Am=Be$. On this branch the angular function becomes
\begin{align}
P=(1-x^2)\big[1-& (m^2-a^2-e^2)\notag\\
&\times(A^2x^2+B^2(1-x^2))\big].
\end{align}
The cancellation of the rotation parameter in the balance equation is a property of the present parametrization, not a claim that the physical force is independent of angular momentum at fixed conserved charges. In the axis-adapted coordinates $\tau=t+2A^2a^3\varphi/(1-A^2a^2)$ and $\varphi$, the horizon coefficient entering the area and surface gravity is $(1+A^2a^2)(r_H^2+a^2)/(1-A^2a^2)$ instead of $\mathcal D_H$. On the positive signed axial conformal branch, the charges are
\begin{equation}
Q_m-iQ_e=\frac{Ce(1-iAa)}{1-A^2a^2}.
\end{equation} Both charges vanish when $e=0$. At $A=0$ the ratio of cone-angle coefficients is $[(1+Be)/(1-Be)]^2$, generically different from the unit ratio of the charged OP solution \cite{KN}. 

For nonextremal balanced solutions, the second radial factor is
\begin{equation}
1+B^2[(r-m)^2-\sigma^2]-A^2(r-m)^2.
\end{equation}
For $m>0$ and $0<e<m$, balance implies $A<B$ (taking $B>0$). If $B^2\sigma^2<1$, this factor is positive for every real $r$. In particular there is no additional radial Killing horizon outside $r_+$. The same inequality ensures positivity of the angular function. If also $A^2a^2<1$, the axial normalization is finite. These conditions define an open subset of the balanced parameter surface.

In this domain the north conformal end lies at $r_0=m+1/A$. Since $A\sigma<1$, it lies beyond $r_+=m+\sigma$. The conformal polynomial is positive in the angular interior between these radii, and the metric denominator is positive there for $r>0$. 

The balanced branch has a smooth limit as the intrinsic charge tends to zero at fixed mass, rotation and background coefficient: its acceleration then tends to zero. Conversely, at fixed nonzero charge, a stationary member of this sector cannot be balanced merely by changing the azimuthal period.  The charge-dependent odd term in the angular function supplies the relevant asymmetry, whereas the even terms determine the common period.

On the balanced branch $B^2-A^2=B^2(a^2+\sigma^2)/m^2$. Thus a rotating balanced extremal solution remains subcritical; the critical balanced endpoint is static and extremal.

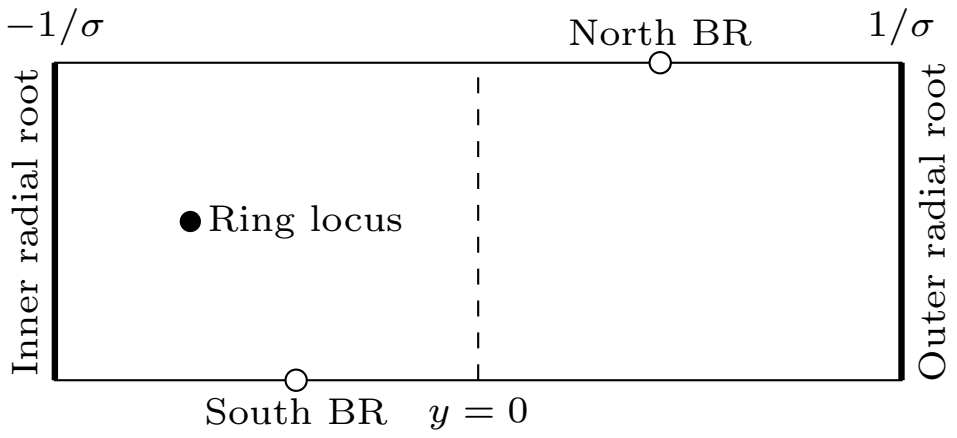
\begin{figure}[t]
\centering
\begin{tikzpicture}[x=2.8cm,y=1.05cm,font=\scriptsize]
\draw (-1,-1) rectangle (1,1);
\draw[very thick] (-1,-1)--(-1,1) (1,-1)--(1,1);
\draw[dashed] (0,-1)--(0,1);
\draw[fill=white] (.43,1) circle (2pt) node[above]{North BR};
\draw[fill=white] (-.43,-1) circle (2pt) node[below]{South BR};
\fill (-.68,0) circle (2pt) node[right]{Ring locus};
\node[above] at (-1,1){$-1/\sigma$};
\node[above] at (1,1){$1/\sigma$};
\node[below] at (0,-1){$y=0$};
\node[rotate=90,above] at (-1,0){Inner radial root};
\node[rotate=90,below] at (1,0){Outer radial root};
\end{tikzpicture}
\caption{Balanced subcritical orbit-space block (schematic). The dashed line is the radial coordinate transition, not a horizon. The relative horizontal positions of the ring and south conformal end depend on the parameters.}\label{fig:orbit}
\end{figure}

For the nonextremal balanced branch, introduce $y=1/(r-m)$. The rescaled functions are
\begin{align}
y^2U&=(y-Ax)^2+B^2(1-\sigma^2y^2)(1-x^2),\\
y^4Q&=(1-\sigma^2y^2)[B^2-A^2+(1-B^2\sigma^2)y^2],\\
y^2\rho^2&=(1+A^2a^2)[(1+my)^2+a^2x^2y^2].
\end{align}
At $y=0$ the rescaled functions are positive in the angular interior. The radial coefficient and Killing terms remain finite after extracting the corresponding powers of $y$ and replacing $\psi$ by $y^2\psi$. The Killing determinant is
\begin{equation}
\left.\det G\right|_{y=0}=-\frac{(B^2-A^2)P}{[A^2x^2+B^2(1-x^2)]^2}.
\end{equation}
It is strictly negative for $-1<x<1$ on the admissible branch. The metric thus extends locally through $y=0$, which is not a radial Killing horizon. The axial conformal zeros occur at $(y,x)=(A,1)$ and $(-A,-1)$. Their BR radii, obtained at $r=m\pm A^{-1}$, are generally unequal. Figure~\ref{fig:orbit} shows the orbit-space block, not a global causal diagram. Smooth continuation of the Maxwell field across $y=0$ is not established here.

The stationary Kerr--Newman--BR extension, including its two BR ends and ring singularity, was studied in Ref.~\cite{KNextension}. At finite acceleration, for $a\ne0$, the denominator vanishes at $y=-1/m$, $x=0$, inside the extended radial interval. Simultaneous axial regularity does not, however, guarantee curvature or causal regularity of the extended spacetime.

\textit{Extremal black holes.---} Flux expulsion and effective near-horizon parameters have been studied for extremal magnetized black holes \cite{HB}. For $e=0$ and $m^2+n^2=a^2$, on a regular horizon section with $1-Amx>0$, the regularized conformal function and its first derivatives vanish at $r=m$, since $U-(1-Arx)^2=B^2(r-m)^2(1-x^2)$. The pullbacks of both $F$ and $\star F$ to the horizon section vanish, since the regularized potential is linear in the subtracted conformal function and its first derivatives. In the NUT sector it does not imply a global flux prescription across Misner strings. For balanced charged extremality with $n=0$, $Am=Be$ and $m^2=a^2+e^2$, one has $P=1-x^2$ and $Q=(r-m)^2[1+(B^2-A^2)(r-m)^2]$. After axial normalization the near-horizon geometry is that of extremal Kerr--Newman with effective parameters
\begin{align}
m_{\rm eff}&=m\sqrt{1+A^2a^2},\\
a_{\rm eff}&=a\sqrt{1+A^2a^2},\\
Q_m&=e,\qquad Q_e=Aae.
\end{align}
The charges are evaluated with the regular axial period, $C=1-A^2a^2$. Although the explicit quadratic background term drops out of the limiting potential, the electric charge induced by the relative electromagnetic orientation survives. The intrinsic horizon metric in the balanced case is
\begin{align}
 \dif s_H^2=(1+A^2a^2)\bigg[&\frac{m^2+a^2x^2}{1-x^2}\,\dif x^2\notag\\
 &+\frac{(m^2+a^2)^2(1-x^2)}{m^2+a^2x^2}\,\dif \Phi^2\bigg],
\end{align}
where $\Phi$ has period $2\pi$. Its area is $4\pi(1+A^2a^2)(m^2+a^2)$, and the squared charge magnitude is $e^2(1+A^2a^2)$. The effective parameters therefore obey the ordinary extremal Kerr--Newman relation. At $a=0$, the balanced extremal solution has $A=B$ (for $m=e>0$), and its near-horizon geometry is Bertotti--Robinson with radius $m$.

For $n=0$, $Am=Be$ and $m^2=a^2+e^2$, put $c=1-A^2a^2>0$, $K=1+A^2a^2$ and $H=m^2+a^2$. Introduce the adapted coordinates $\tau=t+2A^2a^3\varphi/c$ and $\phi_0=\varphi/c$. The near-horizon coordinates are obtained by setting
\begin{align} r&=m+\epsilon R,\qquad \tau=\frac{HK}{c\epsilon}T,\\ \phi_0&=\Phi+\frac{a(1+A^2m^2)}{KH}\frac{HK}{c\epsilon}T.\end{align}
Taking $\epsilon\to0$ gives
\begin{align}
\dif s^2_{\rm NH}={}&(1+A^2a^2)(m^2+a^2x^2)\notag\\
&\times\left(-R^2\,\dif T^2+\frac{\dif R^2}{R^2}+\frac{\dif x^2}{1-x^2}\right)\notag\\
&+\frac{(1+A^2a^2)(m^2+a^2)^2(1-x^2)}{m^2+a^2x^2}\notag\\
&\times\left(\dif \Phi+\frac{2amR}{m^2+a^2}\,\dif T\right)^2.
\end{align}
For nonzero rotation the limiting geometry is not a Bertotti--Robinson product. The intrinsic electromagnetic flux survives in the charged balanced limit; the limiting field is derived in the End Matter.

\textit{Discussion.---} The representation retains independent acceleration and NUT parameters in the absence of Kerr rotation. Its factorized structure functions allow the horizon and rod structures, Bertotti--Robinson conformal ends and electromagnetic equilibrium to be determined explicitly. In the NUT-free sector, simultaneous axial regularity is possible on the balanced rotating branch, although the extended geometry need not be causally regular. A more general parametrization incorporating additional electromagnetic freedom, together with a detailed analysis of its geometrical properties, will be presented separately.

\section*{End Matter}
\textit{Projective construction.---} On a generic real patch put $d=n^2-a^2$ and choose a root $k$ of
\begin{equation}Ad(k^2-1)+a(1+A^2d)k=0.\end{equation}
Define the angular coefficients $u=(a+kAd)/n$, $v=(ka-Ad)/(kn)$ and the radial coefficients $j=k+Aa$, $h=1-kAa$. Put $\lambda^2=j/h$. The projective denominators are $D_r=n+jr$ and $D_x=1+vx$, with $C_0=n(1+k^2)/h$. The canonical coordinates are
\begin{equation}p=\lambda(1+ux)/D_x,\quad q=\lambda(hr-kn)/D_r.\end{equation}
With $L=\lambda(1+ik)$, $J_x=\lambda(u-v)$ and $J_r=\lambda n(1+k^2)$, one obtains $q+ip=L\zeta/(D_rD_x)$ and $U_{\rm OP}=C_0^2U/(D_rD_x)^2$. The canonical polynomial $U_{\rm OP}=\sum c_{ij}p^iq^j$ obeys $c_{20}+c_{02}=0$. Its remaining normalization conditions are $c_{00}=1$ and $c_{11}=-2$, attainable on $c_{00}>0$, $c_{11}<0$ by setting $p=\ell\widehat p$, $q=\ell\widehat q$ and $\widehat U=sU_{\rm OP}$, where $s=1/c_{00}$ and $\ell^2=-2/(sc_{11})$. The corresponding structure functions scale by $1/(s\ell^4)$, the canonical Killing coordinates by $\eta=\widehat\eta/(s\ell)$ and $\sigma_{\rm OP}=\widehat\sigma_{\rm OP}/(s\ell^3)$, and $\widehat c'=s^{3/2}\ell^3c'$. The coefficient constraint reduces to $(1+A^2a^2)\nu^2=B^2e^2(1-A^2d)$. 

The coordinate derivatives and inverse transformation are
\begin{align}
p_{,x}&=J_x/D_x^2,&q_{,r}&=J_r/D_r^2,\\
x&=\frac{\lambda-p}{vp-\lambda u},&r&=\frac{n(q+k\lambda)}{\lambda h-jq}.
\end{align}
The chart requires real nonzero $\lambda$, nonzero $J_xJ_r$ and nonvanishing projective denominators. For $a=0$ and $An\ne0$, the root $k=1$ gives $\lambda=1$, $J_x=2An$ and $J_r=2n$. The derivative of the phase equation with respect to $k$ is then $2An^2$, so the chart persists for sufficiently small nonzero $a$.

In the unshifted time coordinate $t_*=t-2a\varphi$, the Killing transformation is
\begin{align}
\dif\eta&=\frac{C_0^2[u\,\dif t_*+(au-n)\,\dif\varphi]}{J_r(u-v)},\\
\dif\sigma_{\rm OP}&=\frac{C_0^2[v\,\dif t_*+(av-n)\,\dif\varphi]}{J_r\lambda^2(u-v)}.
\end{align}
The canonical Killing forms pull back to $C_0^2\vartheta/(J_rD_x^2)$ and $C_0^2\psi/(J_xD_r^2)$; the structure functions are
\begin{align}P_{\rm OP}&=|L|^2J_x^2P/(C_0^2D_x^4),\\Q_{\rm OP}&=|L|^2J_r^2Q/(C_0^2D_r^4).\end{align}
Substitution gives the physical metric.

The discriminants $4B^2P=2UU_{,rr}-U_{,r}^2$ and $4B^2Q=U_{,x}^2-2UU_{,xx}$ reproduce the canonical quartics of Ref.~\cite{OP} with $|c'|^2=B^2C_0^6/(4|L|^2J_x^2J_r^2)$. Writing $D=D_rD_x$, the angular Wronskian transforms according to
\begin{multline}
\overline{(q+ip)}\Omega_{{\rm OP},p}
-\Omega_{\rm OP}\overline{(q+ip)}_{,p}\\
=\frac{\bar L C_0 D_x^2}{J_x D^2}
(\bar\zeta\Omega_{,x}-\Omega\bar\zeta_{,x}).
\end{multline}
Here the signed square roots are chosen consistently on the patch. The radial identity is obtained by replacing $p,x,J_x,D_x$ with $q,r,J_r,D_r$. The derivatives of $D$ cancel in each Wronskian. Dividing by $p^2+q^2=|L|^2\rho^2/D^2$ and substituting the Killing forms gives the common normalization of the two terms. The canonical complex potential pulls back to the physical Wronskians with constant prefactor $C_0^3/(2\bar c' L J_xJ_r)$ in place of $1/B$; its magnitude is $1/|B|$, and the phase is fixed by duality. The local field equations thus follow from the canonical solution on invertible patches where its normalization is admissible. Regular exceptional limits follow by continuity of the local field equations; this does not imply global equivalence.

\textit{Complex electromagnetic potential.---} For the simultaneous calculation of electric and magnetic fluxes, introduce the complex potential
\begin{align}
\mathscr A=\frac{1}{B\rho^2}\big[&-i(\bar\zeta\Omega_{,x}-\Omega\bar\zeta_{,x})\vartheta\notag\\
&+(\bar\zeta\Omega_{,r}-\Omega\bar\zeta_{,r})\psi\big].
\end{align}
It satisfies $\operatorname{Re}\mathscr A=A_{\rm EM}$ and $\dif\mathscr A=F-i\star F$. For an oriented closed horizon section $\mathcal S$, the two fluxes are therefore obtained together as
\begin{equation}
Q_m-iQ_e=\frac{1}{4\pi}\int_{\mathcal S}\dif\mathscr A.
\end{equation}
For a common axial generator with period $2\pi C$, this integral reduces to the difference of the contractions of the potential with that generator at the poles, multiplied by $C/2$ (with the orientation of the flux integral). Magnetic potentials are understood patchwise.

\textit{Electromagnetic alignment.---} In the exterior, use the orthonormal coframe
\begin{align}
E^0&=\frac{\sqrt Q}{\Omega\rho}\vartheta,& E^1&=\frac{\rho\,\dif r}{\Omega\sqrt Q},\\
E^2&=\frac{\rho\,\dif x}{\Omega\sqrt P},& E^3&=\frac{\sqrt P}{\Omega\rho}\psi.
\end{align}
The coframe volume form is opposite to the chosen coordinate orientation. With $\mathscr F=\tfrac12\mathscr F_{ab}E^a\wedge E^b=\dif\mathscr A$, the off-diagonal components are given in Eq.~\eqref{eq:nonalignment}. For the diagonal components, put $w=\bar\zeta$, $S=\rho^2$ and
\begin{align}
M_r&=\mathcal D\mathcal C_{,r}-\mathcal C\mathcal D_{,r},\\
M_x&=\mathcal B\mathcal A_{,x}-\mathcal A\mathcal B_{,x}.
\end{align}
Direct substitution gives
\begin{align}
2w_{,x}S-wS_{,x}-iwM_r&=0,\\
-2w_{,r}S+wS_{,r}-iwM_x&=0,\\
w_{,r}S_{,x}-w_{,x}S_{,r}+iw_{,x}M_x+iw_{,r}M_r&=0.
\end{align}
These are the coefficients of $\Omega_{,r}$, $\Omega_{,x}$ and $\Omega$ in the diagonal duality residual after clearing its denominator; the mixed derivatives cancel. The diagonal components satisfy $\mathscr F_{23}=i\mathscr F_{10}$, completing the local duality identity. Vanishing at a radial root does not establish alignment in a regular horizon frame.

\textit{Radial discriminant and turning points.---} For $A^2\ne B^2$, its roots are $m+[A(Am-\nu)\pm\sqrt{\mathfrak D}]/(B^2-A^2)$. In the critical case the factor is linear unless $\nu=Am$, when it is constant. Thus subcritical acceleration does not by itself exclude additional roots. On the admissible balanced branch $\mathfrak D<0$.

Consider a simple outer additional root $r_{\rm A}>r_+$ with $P,Q>0$ between the horizons and $A,B>0$. At this root $B^2\Delta=(\nu-Ar_{\rm A})^2-1$, and $U=(x+\nu-Ar_{\rm A})^2$. Integrating $z_{,x}$ gives the additional horizon rod length
\begin{equation}
L_{\rm A}=\frac{|Q'(r_{\rm A})|}{(\nu-Ar_{\rm A})^2-1}
=\frac{2\sqrt{\mathfrak D}}{B^2}.
\end{equation}
The regular outer black-hole horizon has $|\nu-Ar_+|<1$, whereas $\nu-Ar_{\rm A}<-1$. Hence the north conformal end lies between these radial roots. It splits the north axial boundary into two infinite segments. On the south axis, putting $r_{\rm S}=(\nu-1)/A$, the Weyl equation reduces to $z_{,r}=-\Delta(r_{\rm S})/(r-r_{\rm S})^2$. Integrating from $r_+$ to $r_{\rm A}$ and using $\Delta(r_{\rm S})=(r_{\rm S}-r_+)(r_{\rm S}-r_-)$ gives the finite separation
\begin{equation}
L_{\rm S}=\frac{(r_--r_{\rm S})(r_{\rm A}-r_+)}{r_{\rm A}-r_{\rm S}}.
\end{equation}
For simple regular poles, the boundary ordering is shown in Fig.~\ref{fig:five}. With the black-hole rod centered at zero, the four turning points are $z_4=\sigma$, $z_3=-\sigma$, $z_2=-\sigma-L_{\rm S}$ and $z_1=z_2-L_{\rm A}$. Global injectivity of the Weyl map is not assumed.

\textit{Extremal near-horizon geometry.---} We use the corotating coordinates defined in the Letter, with $c=1-A^2a^2$, $K=1+A^2a^2$ and $H=m^2+a^2$. For the limiting electromagnetic field, write $r-m=\epsilon R$. The gauge-subtracted conformal function is $Bex+\tfrac12 B^2(1-x^2)\epsilon^2R^2+O(\epsilon^3)$. Its remainder has radial derivative $O(\epsilon)$ and angular derivative $O(\epsilon^2)$. Since $\vartheta=O(\epsilon^{-1})$ and $\psi=O(1)$, the remainder contributes only $O(\epsilon)$ to the scaled potential. The surviving parent term is
\begin{equation}
\mathscr A_0=-\frac{e(1-iAa)}{K(r^2+a^2x^2)}(ir\vartheta+x\psi).
\end{equation}
With $\chi=\partial_\tau+\omega_H\partial_{\phi_0}$ and $\omega_H=a(1+A^2m^2)/(KH)$, its horizon contraction is
\begin{equation}
\left.\mathscr A_0(\chi)\right|_{r=m}=-\frac{iemc(1-iAa)}{KH}.
\end{equation}
Subtract the constant horizon contraction by a local gauge transformation. With $W=m^2+a^2x^2$, the surviving coefficients are
\begin{align}
(\mathscr A_{\rm NH})_\Phi&=e(1-iAa)\frac{Hx+iam(1-x^2)}{W},\\
(\mathscr A_{\rm NH})_T&=e(1-iAa)\frac{2amx+i(m^2-a^2x^2)}{W}R.
\end{align}
The latter is obtained by multiplying $\partial_r[\mathscr A_0(\chi)]_{r=m}$ by $HK R/c$. Combining the two coefficients gives
\begin{align}
\mathscr A_{\rm NH}=e(1-iAa)\bigg[&\frac{Hx+iam(1-x^2)}{W}\notag\\
&\times\left(\dif\Phi+\frac{2amR}{H}\,\dif T\right)\notag\\
&+\frac{i(m^2-a^2)}{H}R\,\dif T\bigg].
\end{align}
The effective parameters given in the Letter satisfy
\begin{equation}
m_{\rm eff}^2-a_{\rm eff}^2=Ke^2=Q_m^2+Q_e^2.
\end{equation}
The surviving field agrees with that of extremal Kerr--Newman in the stated duality convention.
\end{document}